\documentclass[aps,pra,reprint]{revtex4-2}
 \usepackage{amsmath}
\usepackage{txfonts}
\usepackage{graphicx}
\usepackage{dcolumn}
\usepackage{bm}
\usepackage{color}
\usepackage{braket}
\usepackage{bbm}
\usepackage{float}
 \usepackage{placeins}

\usepackage[colorlinks=true,linkcolor=blue,urlcolor=blue,
anchorcolor=blue,citecolor=blue,bookmarksnumbered]{hyperref}
 
\usepackage{amssymb}
\begin{document}
	\title{Motional Damping of Vibronic Dynamics near Conical Intersections in Trapped Rydberg Ions}
\author{Wissal Guelfani$^1$, Abdessamad Belfakir$^1$, Herschel Rabitz$^2$ and Ahmed Ratnani$^1$}

\affiliation{$^1$ The UM6P Vanguard Center, Mohammed\, VI\, Polytechnic \,University \,(UM6P),  Rocade Rabat-Salé, 
\,Technopolis,\, 11103\, Morocco.\\$^2$ Department of  Chemistry, Princeton University, Princeton, NJ 08544, USA.}
\begin{abstract}
We investigate motional damping of vibronic dynamics
near sloped and peaked conical intersections in two
trapped Rydberg ions, including independent electronic
spontaneous emission. A local Lindblad master equation
describes phonon loss from both vibrational modes
into reservoirs with zero effective thermal occupation.
For the same initial preparation and coupling strengths,
the two geometries exhibit different transient responses:
the breathing-mode phonon population decreases smoothly
in the sloped case, whereas pronounced oscillations
accompany relaxation in the peaked case. We relate
this contrast to the different electronic-state-dependent
forces and the initial displacement relative to the
diabatic potential minima. Increasing motional damping
accelerates the removal of residual vibrational excitation
in both geometries. For the sloped case, varying the
electronic decay rate produces only small changes
in the mean breathing position and phonon population
within the parameter range examined. Electronic--vibrational coupling products decay even
when residual position oscillations persist, while
motional damping further suppresses their transient
oscillations. Negativity calculations reveal broadly similar
entanglement dynamics in the two geometries, with
phonon loss suppressing many transient entanglement
peaks. These results
distinguish the roles of electronic relaxation and
direct phonon loss in the vibrational dynamics of
engineered conical-intersection models.
\end{abstract}

\maketitle
\section{Introduction}

Coupling to an environment modifies the evolution of quantum
systems through relaxation, fluctuations, and loss of coherence \cite{scully1997quantum,breuer2007theory,Chen2016,Gelman2005,BurghardtHynes2006,Cederbaum2005}.
Understanding these processes is essential for assessing the
robustness of coherent dynamics and for designing controllable
quantum devices. In systems with quantized motion, damping
provides a channel for removing vibrational excitations.
When motion is coupled to internal electronic states, however,
its influence extends beyond vibrational relaxation: it can
also modify electronic transitions and the spatial evolution
of the system \cite{Cederbaum2005}. Trapped-ion reservoir engineering provides
a framework for investigating such interplay between coherent
coupling and motional dissipation \cite{Poyatos1996}.

Conical intersections (CIs) provide a fundamental setting
for exploring coupled electronic and vibrational dynamics \cite{hamm2012vibrational}.
They occur where electronic potential-energy surfaces
become degenerate, leading to a breakdown of the
Born--Oppenheimer approximation and strong coupling
between electronic and nuclear motion
\cite{yarkony1996diabolical,Baer,domcke2004conical}.
Dynamics near these degeneracies can involve nonadiabatic
electronic transitions, wavepacket branching, and
geometric-phase effects
\cite{bohm2003geometric,Ryabinkin2017,babikov2006photoelectron}.
 {Experiments using trapped ions have demonstrated
quantum simulations of CI dynamics, including
the direct observation of geometric-phase interference
\cite{whitlow2023quantum,valahu2023direct}.}
The relevance of CI dynamics extends from ultracold
atomic and molecular systems
\cite{wallis2009conical,Wuster2011}
to molecular photochemistry
\cite{robb2000computational,Chen2019}
and the photophysics of extended molecular materials
\cite{Nelson2020}.
CIs also play important roles in biological photochemistry,
including the relaxation of photoexcited nucleobases
\cite{barbatti2010relaxation}
and the photoisomerization underlying vision
\cite{schoenlein1991first,Polli}.
These processes form part of the broader study of
light-driven molecular dynamics, which also encompasses
electron transfer in artificial photosynthesis
\cite{Hammarstrom2008}.
In molecules, nonadiabatic evolution often unfolds on
femtosecond timescales, requiring ultrafast experimental
probes \cite{mcfarland2014ultrafast,young2018roadmap,adachi2019probing}.
Complementary theoretical approaches explore how
time- and frequency-resolved fluorescence, stimulated
Raman signals, and two-dimensional electronic spectroscopy
can reveal dynamics near CIs
\cite{Chen2019,Kowalewski2015,KitneyHayes2014}.
The resulting vibronic evolution depends on both the
geometry of the intersecting surfaces and the initial
preparation \cite{domcke2004conical}.
Environmental coupling introduces additional relaxation
channels, raising questions about how electronic decay
and phonon loss jointly modify vibrational motion
and how this response depends on the geometry of
the intersecting surfaces.

Trapped Rydberg ions offer a controllable platform for
investigating these questions \cite{gambetta2021exploring}. Their high polarizability,
strong interactions, and quantized collective motion allow
electronic and vibrational degrees of freedom to be coupled
in an experimentally relevant setting
\cite{Mokhberi2020}.
Gambetta \textit{et al.} proposed engineering CIs in trapped
Rydberg ions and exploring their associated nonadiabatic
dynamics on microsecond time scales
\cite{gambetta2021exploring}.
This approach connects concepts from molecular dynamics
with the preparation and control capabilities of trapped-ion
systems.

Subsequent  {theoretical} studies have extended the range of CI phenomena
accessible in this platform. In particular, vibronic dynamics
has been explored near a sloped CI, where engineered
electronic--vibrational interactions introduce a common tilt
of the intersecting potential-energy surfaces
\cite{belfakir2026exploring}. Related work examined entanglement
in trapped Rydberg ions using engineered CIs and individual-ion
addressing \cite{BELFAKIR2026170617}.
Engineered CIs have also been investigated as a resource for
directional motional control under optimized driving
\cite{hdxg-fg74}. Together,  {these theoretical predictions } highlight
the role of CI-mediated dynamics in electronic correlations
and vibrational control. Rydberg states have finite lifetimes, and spontaneous
emission can therefore limit the duration of coherent
electronic--vibrational dynamics
\cite{Saffman2010,Mokhberi2020,Shao2024}. The influence of spontaneous emission on CI dynamics has
also been investigated \cite{ChaudharyNathLi2024}. Finite Rydberg
lifetimes were found to damp electronic and vibrational
oscillations and reduce spin--phonon correlations as population
leaves the electronic subspace supporting the CI. Nevertheless,
oscillatory signatures of the coupled dynamics remain visible
at early times, particularly for strong spin--phonon coupling.
These findings motivate distinguishing electronic relaxation
from direct motional damping, which acts on the vibrational
degrees of freedom.

Electronic spontaneous emission and motional damping
act through different physical channels. Electronic
decay changes the internal state and can transfer
population outside the subspace supporting the CI,
whereas phonon loss directly removes vibrational
excitation. Their combined influence cannot generally
be inferred from either process alone, because
electronic relaxation changes the forces acting on
the motion, while motional damping modifies the
coupled electronic--vibrational evolution.
This motivates examining how phonon loss affects
vibrational dynamics in the presence of finite
Rydberg lifetimes and whether the response differs
between sloped and peaked CI geometries.
 
 {In this work, we theoretically and numerically investigate
motional damping near sloped and peaked CIs, including
independent electronic spontaneous emission from both ions.
Our aim is to identify how the common surface tilt
modifies vibrational relaxation and electronic--vibrational
entanglement within an effective trapped Rydberg-ion model.
The sloped Hamiltonian follows an existing theoretical
proposal, while the peaked Hamiltonian serves as a
reference obtained by removing the scalar tilt.
The motional reservoirs are treated phenomenologically.}
We describe phonon loss from the breathing and
transverse modes using local Lindblad dissipators
with zero effective reservoir occupation.
For identical initial preparation and coupling
strengths, we compare the mean positions and phonon
populations with and without motional damping.
We further vary the electronic decay rate and the
motional damping strength to examine their influence
on vibrational relaxation. We also evaluate the electronic--vibrational
negativity to determine whether the contrasting
vibrational responses are accompanied by
different entanglement dynamics.

For the parameters considered, the sloped geometry
exhibits a smooth decrease in the breathing-mode
phonon population under damping, whereas the peaked
geometry displays pronounced transient oscillations.
Increasing the motional damping rate accelerates
the removal of residual vibrational excitation
in both geometries. In the sloped case, the mean
breathing position and phonon population depend
only weakly on the electronic decay rate over
the range examined. These comparisons identify
how the surface tilt and the two relaxation
channels shape the mean vibrational dynamics.

The remainder of this paper is organized as follows.
Section~\ref{Model} introduces the sloped and peaked
CI Hamiltonians, the master equation including
electronic emission and motional damping, and the
initial preparation and observables.
Section~\ref{Discussion} presents the mean vibrational
observables and electronic--vibrational coupling products
for both geometries and examines their dependence on
the electronic decay and motional damping rates.
Section~\ref{Conclusions} summarizes the findings
and discusses possible extensions.
\section{Physical Model and Master Equation}\label{Model}
\subsection{Sloped CI Hamiltonian}
We consider two ions of mass $m$ confined in a linear Paul trap, each
with a ground state $|g\rangle$ and a Rydberg state $|r\rangle$.
Following the construction of Ref.~\cite{belfakir2026exploring},
a sloped CI is engineered by combining the
spatial gradient of the Rydberg--Rydberg interaction along
the breathing coordinate with a position-dependent
standing-wave laser coupling along the transverse direction.
In the Lamb--Dicke regime and under the antiblockade
condition, the relevant electronic dynamics is restricted
to the symmetric single-excitation state
\begin{equation}
|+\rangle=\frac{|rg\rangle+|gr\rangle}{\sqrt{2}}
\end{equation}
and the doubly excited state $|rr\rangle$.
The state $|gg\rangle$ is far off resonance, while the
antisymmetric single-excitation state is decoupled within
the effective model~\cite{belfakir2026exploring}. Within this two-state electronic subspace, we introduce
the identity operator $S_0$ and the pseudospin operators
$S_z$ and $S_x$:
\begin{equation}
\begin{aligned}
S_0 &= |+\rangle\langle+|+|rr\rangle\langle rr|,\\
S_z &= |rr\rangle\langle rr|-|+\rangle\langle+|,\\
S_x &= |+\rangle\langle rr|+|rr\rangle\langle+|.
\end{aligned}
\end{equation}
Here, $S_z$ measures the population difference between
the two electronic states, while $S_x$ couples them.
The relevant vibrational degrees of freedom are the relative
breathing coordinate $q_x$ and the transverse center-of-mass
coordinate $Q_y$, with mode frequencies $\omega_x$ and
$\omega_y$, respectively.
In the coordinate representation, the effective Hamiltonian
takes the form
\begin{equation}
\label{Hamiltonian_position}
\begin{aligned}
H_{\mathrm{CI}}={}&
\left(
-\frac{\hbar^2}{2\mu}\frac{\partial^2}{\partial q_x^2}
-\frac{\hbar^2}{2M}\frac{\partial^2}{\partial Q_y^2}
+\frac{\mu\omega_x^2q_x^2}{2}
+\frac{M\omega_y^2Q_y^2}{2}
\right)\otimes S_0\\
&-F_0q_x\otimes(S_0+S_z)
+G_0Q_y\otimes S_x.
\end{aligned}
\end{equation}
Here, $\hbar$ is the reduced Planck constant, $\mu=m/2$ and $M=2m$ are the reduced and total
masses, respectively. The coefficient $F_0$ characterizes
the spatial gradient of the Rydberg--Rydberg interaction,
while $G_0$ describes the spatial gradient of the
laser-induced electronic coupling~\cite{belfakir2026exploring}. In addition, the laser field generating the transverse
electronic--vibrational coupling is taken to be resonant~\cite{belfakir2026exploring}.

The two state-dependent terms couple independent vibrational coordinates to different electronic operators and generate the CI. In the adiabatic representation
\cite{baer2003general,born1996dynamical}, the potential-energy
surfaces are obtained by diagonalizing the electronic
Hamiltonian at fixed vibrational coordinates $(q_x,Q_y)$. For the
present model, they read
\begin{equation}
E_\pm(q_x,Q_y)
=
\frac{\mu\omega_x^2q_x^2}{2}
+\frac{M\omega_y^2Q_y^2}{2}
-F_0q_x
\pm\sqrt{F_0^2q_x^2+G_0^2Q_y^2}.
\end{equation}
The surfaces intersect at \(q_x=Q_y=0\). The scalar term \(-F_0q_x\) tilts both surfaces equally along the breathing coordinate and produces the sloped geometry. 

For the study of the vibronic dynamics, we express the
vibrational motion in the harmonic-oscillator Fock basis. For each mode ${j}\in\{x,y\}$,
the annihilation and creation operators, $a_{j}$ and
$a_{j}^\dagger$, remove and add one phonon:
\begin{equation}
a_{j}|n_{j}\rangle
=\sqrt{n_{j}}\,|n_{j}-1\rangle,
\qquad
a_{j}^\dagger|n_{j}\rangle
=\sqrt{n_{j}+1}\,|n_{j}+1\rangle,
\end{equation}
with $a_{j}|0_{j}\rangle=0$ and bosonic commutation
relations $[a_{j},a_k^\dagger]=\delta_{jk}$.
The vibrational coordinates are expressed as
\begin{equation}
q_x=q_0(a_x+a_x^\dagger),
\qquad
Q_y=Q_0(a_y+a_y^\dagger),
\end{equation}
where
\begin{equation}
q_0=\sqrt{\frac{\hbar}{2\mu\omega_x}},
\qquad
Q_0=\sqrt{\frac{\hbar}{2M\omega_y}}
\end{equation}
are the zero-point lengths. 

After omitting common energy offsets within the CI subspace, the effective Hamiltonian given in Eq. (\ref{Hamiltonian_position}) reads
\begin{equation}
\begin{aligned}
H_{\mathrm{CI}}={}&
\left(
\hbar\omega_x a_x^\dagger a_x
+\hbar\omega_y a_y^\dagger a_y
\right)\otimes S_0\\
&-g_x(a_x+a_x^\dagger)\otimes S_0\\
&-g_x(a_x+a_x^\dagger)\otimes S_z
+g_y(a_y+a_y^\dagger)\otimes S_x .
\end{aligned}
\end{equation}
where the parameters \(g_x=F_0q_0\) and \(g_y=G_0Q_0\) have units of energy.

\subsection{Peaked CI Hamiltonian}
 {A theoretical proposal for realizing a peaked CI
in trapped Rydberg ions combines state-dependent
confinement with dipolar exchange interactions
\cite{gambetta2021exploring}.}
In that proposal, the electronic subspace consists of two
pair states in which two distinct Rydberg levels are exchanged
between the ions, while both branching coordinates describe
relative ion displacements. The unequal polarizabilities
of these levels, together with a static transverse electric
field and the spatially dependent exchange interaction,
generate the required electronic--motional couplings.

Here, we consider a peaked-CI reference model in the
$\{|+\rangle,|rr\rangle\}$ electronic basis and the
$(q_x,Q_y)$ coordinates defined above. This model shares
the two-coordinate pseudospin structure of
Ref.~\cite{gambetta2021exploring}, while retaining the electronic
states and motional modes of our sloped-CI description.
The effective Hamiltonian is
\begin{equation}
\label{Hamiltonian_position_peaked}
\begin{aligned}
H_{\mathrm{p}}={}&
\left(
-\frac{\hbar^2}{2\mu}\frac{\partial^2}{\partial q_x^2}
-\frac{\hbar^2}{2M}\frac{\partial^2}{\partial Q_y^2}
+\frac{\mu\omega_x^2q_x^2}{2}
+\frac{M\omega_y^2Q_y^2}{2}
\right)\otimes S_0\\
&-F_0q_x\otimes{S}_z
+G_0Q_y\otimes S_x.
\end{aligned}
\end{equation}
In the coordinate representation, its adiabatic potential-energy surfaces read
\begin{equation}
\begin{aligned}
E_\pm^{\mathrm{p}}(q_x,Q_y)
={}&\frac{\mu\omega_x^2q_x^2}{2}
+\frac{M\omega_y^2Q_y^2}{2}\\
&\pm\sqrt{F_0^2q_x^2+G_0^2Q_y^2}.
\end{aligned}
\end{equation}
The electronic degeneracy remains at $q_x=Q_y=0$, while
the common linear tilt is absent.

Using the creation and annihilation operators introduced
above and omitting the constant zero-point energy,
we express the peaked-CI Hamiltonian as
\begin{equation}
\begin{aligned}
H_{\mathrm{p}}={}&
\left(
\hbar\omega_xa_x^\dagger a_x
+\hbar\omega_ya_y^\dagger a_y
\right)\otimes S_0\\
&-g_x(a_x+a_x^\dagger)\otimes S_z
+g_y(a_y+a_y^\dagger)\otimes S_x.
\end{aligned}
\end{equation}
 {Here, the peaked Hamiltonian serves as a theoretical
reference obtained by removing the common scalar
tilt from the sloped Hamiltonian. Keeping the coupling
strengths and initial preparation unchanged allows us
to isolate the influence of this tilt on motional
relaxation. This comparison is performed at the model
level; independently removing the scalar tilt while
preserving the remaining interactions would require
a separate experimental implementation.}
\subsection{Master Equation for Motional Damping}

Vibrational dissipation near molecular CIs has previously
been investigated using multilevel Redfield theory
\cite{KUHL2000227}. These calculations identified a fast
electronic relaxation stage driven by the active CI modes,
followed by slower dynamics associated with vibrational
energy relaxation on the lower adiabatic surface.
They demonstrate that environmental coupling to the
vibrational coordinates can modify both electronic
relaxation and wavepacket evolution.

Electronic spontaneous emission near a CI in trapped
Rydberg ions has been  {theoretically} investigated in
Ref.~\cite{ChaudharyNathLi2024}. Here, we extend the
dissipative description to include phonon loss from
both vibrational modes.

Spontaneous emission can transfer population outside
the electronic CI subspace. We therefore describe the
dynamics in the complete two-ion electronic basis
\begin{equation}
\{|gg\rangle,|gr\rangle,|rg\rangle,|rr\rangle\}.
\end{equation}
The operators $S_0$, $S_z$, and $S_x$ retain their
definitions and act as zero on the orthogonal complement
of the CI subspace. In particular, $S_0$ is a projector
in this enlarged space.

The free vibrational motion remains active in every
electronic state. Consequently, the Hamiltonians are given by
\begin{equation}
\begin{aligned}
\widetilde H_{\mathrm{CI}}
&=H_{\mathrm{CI}}
  +H_{\mathrm{ph}}\otimes(I_{\mathrm{el}}-S_0),\\
\widetilde H_{\mathrm p}
&=H_{\mathrm p}
  +H_{\mathrm{ph}}\otimes(I_{\mathrm{el}}-S_0),
\end{aligned}
\end{equation}
where
\begin{equation}
H_{\mathrm{ph}}
=
\hbar\omega_xa_x^\dagger a_x
+\hbar\omega_ya_y^\dagger a_y,
\end{equation}
and  $I_{\mathrm{el}}$ denotes
the full electronic identity.
Here, the Hamiltonians introduced above are understood
as embedded in the complete electronic space.
{Additional coherent couplings outside the CI subspace
are neglected in this effective description.}

Assuming independent Markovian electronic decay and
motional reservoirs, the density operator obeys the
local Lindblad master equation
\cite{breuer2007theory}
\begin{equation}
\label{eq:master_equation}
\begin{aligned}
\frac{d\rho}{dt}
={}&-\frac{i}{\hbar}[\widetilde H,\rho]
+\sum_{\ell=1}^{2}\mathcal D[L_\ell]\rho\\
&+\sum_{j=x,y}\kappa_j\mathcal D[A_j]\rho,
\end{aligned}
\end{equation}
with $\widetilde H=\widetilde H_{\mathrm{CI}}$ or
$\widetilde H_{\mathrm p}$ for the sloped or peaked
geometry, respectively. The dissipator is
\begin{equation}
\mathcal D[B]\rho
=
B\rho B^\dagger
-\frac12\{B^\dagger B,\rho\}.
\end{equation}
 {We adopt the independent single-ion spontaneous-emission
model used in Ref.~\cite{ChaudharyNathLi2024},
assuming that radiative correlations between the ions
are negligible. Each ion therefore decays through
a local channel, and collective radiative effects
are omitted.} Under this approximation,
the collapse operators are
\begin{equation}
\begin{aligned}
L_1&=\sqrt{\gamma}\,
I_{\mathrm{ph}}\otimes\sigma_-\otimes I_2,\\
L_2&=\sqrt{\gamma}\,
I_{\mathrm{ph}}\otimes I_2\otimes\sigma_-,
\end{aligned}
\end{equation}
where $\sigma_-=|g\rangle\langle r|$, $\gamma$ is the
decay rate of each ion, and $I_2$ is the single-ion
electronic identity. The operator
$I_{\mathrm{ph}}=I_x\otimes I_y$ is the identity on
the two-mode vibrational space, where $I_x$ and $I_y$
are the identity operators for the breathing and transverse
modes, respectively.
The operator $\sigma_{-}$ describes effective $r\to g$ relaxation
without directly changing the motional state.

For motional damping, the phonon-loss operators are
\begin{equation}
A_x=a_x\otimes I_y\otimes I_{\mathrm{el}},
\qquad
A_y=I_x\otimes a_y\otimes I_{\mathrm{el}}.
\end{equation}
The parameters $\kappa_x$ and $\kappa_y$ are the
phonon-number damping rates, with collapse operators
$C_j=\sqrt{\kappa_j}\,A_j$. {The reservoirs have zero
effective thermal occupation and therefore introduce
phonon loss without thermal phonon gain. This assumption
does not require the vibrational modes to be initially
in their vacuum states. Because the motional operators
contain $I_{\mathrm{el}}$, cooling remains active after
electronic decay transfers population outside the
CI subspace.}

Physically, these dissipators represent effective
cooling reservoirs for the bare vibrational modes.
In trapped-ion systems, such reservoirs can be engineered
through motional sideband excitation followed by
dissipative reset of an auxiliary internal degree of
freedom \cite{Poyatos1996}. Engineered motional
reservoirs have also been demonstrated experimentally
\cite{Turchette2000}, while sideband cooling and
controlled motional preparation are established
ingredients of Rydberg-ion experiments
\cite{PhysRevX.7.021038,Niederländer_2023}.

 {We assume electronic-state-independent cooling,
neglecting possible state dependence of the
effective phonon-loss rates. These local phonon-loss
operators do not, in general, describe relaxation
to the ground state of the full interacting Hamiltonian.}

\subsection{Initial Preparation, Observables, and Numerical Method}

We consider an initial state in which the electronic
degrees of freedom occupy $|+\rangle$, the breathing
mode is prepared in a coherent state, and the transverse
mode is in its vacuum:
\begin{equation}
|\psi(0)\rangle
=
|\alpha_x\rangle\otimes|0_y\rangle\otimes|+\rangle,
\qquad
\rho(0)=|\psi(0)\rangle\langle\psi(0)|.
\end{equation}
The breathing-mode coherent state is defined by
\begin{equation}
|\alpha_x\rangle
=
e^{-|\alpha_x|^2/2}
\sum_{n=0}^{\infty}
\frac{\alpha_x^n}{\sqrt{n!}}\,|n_x\rangle,
\end{equation}
where $|n_x\rangle$ denotes a phonon-number state.
For real $\alpha_x$, this preparation gives an initial
dimensionless mean breathing displacement $2\alpha_x$
and zero mean momentum. The transverse mode is initially
centered at the origin. {Coherent-state descriptions of molecular vibrations
have also been developed for anharmonic potentials\cite{ROY2002187,AngelovaHussin2008,MorseCoherent2020}.
Here, the trapped-ion motion is described by harmonic
modes, motivating the use of harmonic-oscillator
coherent states for the initial preparation}. We retain the same initial
preparation when comparing the two CI geometries
and the different dissipative conditions.

To characterize the vibrational motion, we introduce
the dimensionless position operators
\begin{equation}
 X=\frac{q_x}{q_0}=a_x+a_x^\dagger,
\qquad
 Y=\frac{Q_y}{Q_0}=a_y+a_y^\dagger,
\end{equation}
and the phonon-number operators
\begin{equation}
N_x=a_x^\dagger a_x,
\qquad
N_y=a_y^\dagger a_y.
\end{equation}
We also consider the products $X\otimes S_z$ and
$Y\otimes S_x$, whose expectation values determine
the mean contributions of the corresponding
state-dependent interaction terms. For compactness,
we write $XS_z\equiv X\otimes S_z$ and
$YS_x\equiv Y\otimes S_x$ throughout the following.

The expectation value of any observable $O$ is calculated as
\begin{equation}
\langle O\rangle(t)=\operatorname{Tr}[\rho(t)O],
\end{equation}
with identity operators on the remaining degrees of
freedom understood. The mean positions describe the
displacement of the motional distribution, whereas
the phonon populations measure excitation relative
to the bare oscillator vacuum.

We numerically integrate the Lindblad master equation
using the Quantum Toolbox in Python
(QuTiP) \cite{johansson2012qutip,johansson2013qutip}.
The two vibrational modes are represented in truncated
harmonic-oscillator Fock bases,
$n_x=0,\ldots,N_x^{\mathrm{cut}}-1$ and
$n_y=0,\ldots,N_y^{\mathrm{cut}}-1$, where $N_x^{\mathrm{cut}}$ and $N_y^{\mathrm{cut}}$
denote the numbers of retained Fock states for the
breathing and transverse modes, respectively.
The complete four-dimensional electronic space is retained.

 {The parameter comparisons are intended to identify
how the effective vibronic dynamics responds to
changes in electronic decay and motional damping.
The trap frequencies and coherent motional preparation
are consistent with scales demonstrated in trapped
Rydberg-ion experiments
\cite{PhysRevX.7.021038,Niederländer_2023}.
The electronic decay rate depends on the chosen
Rydberg levels and their environment, whereas
the motional damping rates characterize the assumed
cooling reservoirs. We vary these rates independently
within the effective model to distinguish their
influence on the calculated observables.
The selected parameters provide an experimentally
motivated setting, while a complete implementation
of the combined interactions and cooling channels
remains to be established.}
\begin{figure*}[!tp]
    \centering
    \includegraphics[width=\textwidth]
    {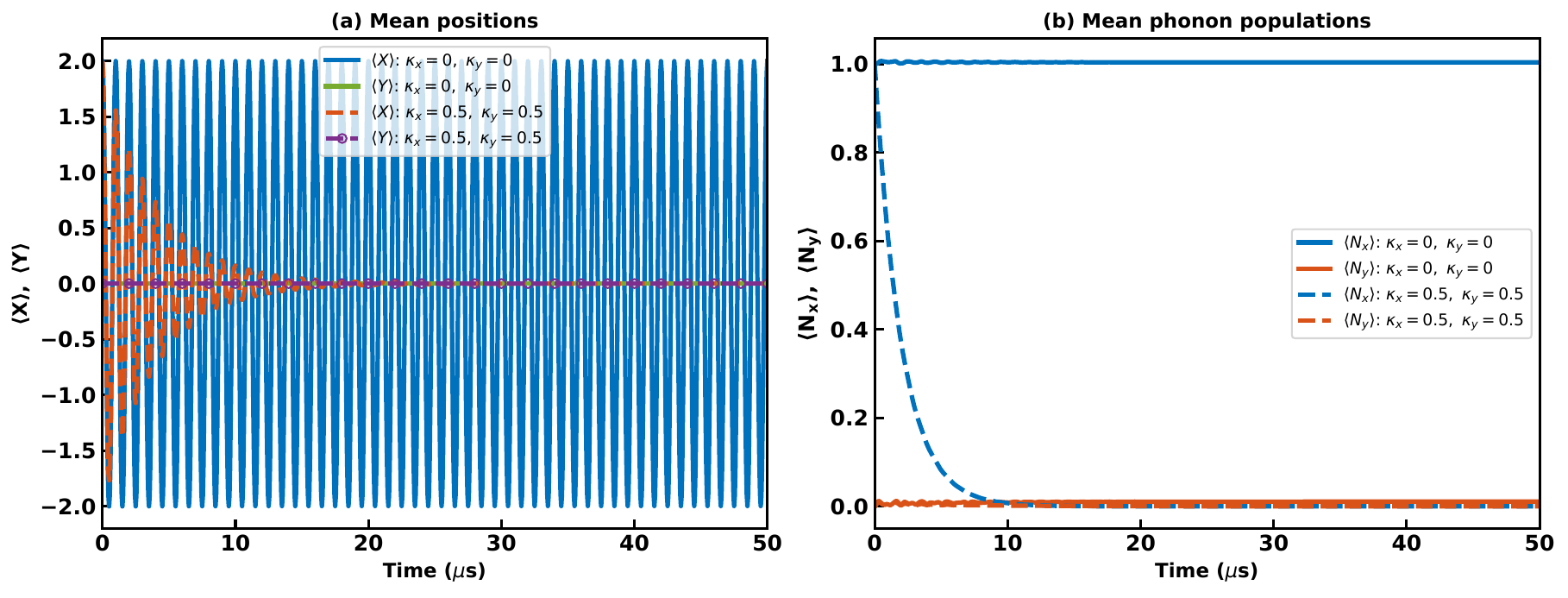}
\caption{
Effect of motional damping on vibrational dynamics
near the sloped CI in the presence of electronic
spontaneous emission.
(a) Mean dimensionless positions
$\langle X\rangle=\langle q_x/q_0\rangle$
and $\langle Y\rangle=\langle Q_y/Q_0\rangle$.
(b) Mean phonon populations
$\langle N_x\rangle$ and $\langle N_y\rangle$.
Solid and dashed curves correspond to evolution
without motional damping,
$\kappa_x=\kappa_y=0$, and with damping at
$\kappa_x=\kappa_y=0.5\,\mu\mathrm{s}^{-1}$,
respectively.
Independent electronic spontaneous emission is
included in both cases at
$\gamma=0.13\,\mu\mathrm{s}^{-1}$ per ion.
The initial state is
$|\alpha_x=1\rangle\otimes|0_y\rangle\otimes|+\rangle$.
The mode frequencies are
$\omega_x/(2\pi)=1\,\mathrm{MHz}$ and
$\omega_y/(2\pi)=1.6\,\mathrm{MHz}$, with coupling
parameters $g_x/(2\pi\hbar)=-0.1\,\mathrm{MHz}$
and $g_y/(2\pi\hbar)=0.1\,\mathrm{MHz}$.
The transverse mean-position curves overlap at zero. Both vibrational modes are truncated to 12 Fock states.
Convergence of the reported observables is checked using larger cutoffs.
The total electronic population is monitored
to verify normalization.
}
    \label{fig:motion_phonons}
\end{figure*}
\section{Results and Discussion}\label{Discussion}
We examine how surface geometry influences vibrational
relaxation through the mean positions, phonon populations,
and electronic--vibrational coupling products.
Throughout this section, electronic spontaneous emission
is included and the motional damping rates are equal,
$\kappa_x=\kappa_y=\kappa$. We first compare
$\kappa=0$ with finite phonon loss, then examine
the dependence on the electronic decay and motional
damping rates.

For concreteness, we consider two trapped
${}^{88}\mathrm{Sr}^{+}$ ions in the numerical
calculations. The theoretical framework can also
be applied to other Rydberg-ion species, provided
that the required electronic--vibrational couplings
can be realized. The parameters and motional damping
rates are specified in the corresponding figure
captions.
\subsection{Motional Damping near the Sloped Conical Intersection}
We begin with the sloped geometry, examining the
relaxation of the mean displacement and vibrational
excitation shown in Fig.~\ref{fig:motion_phonons}.

In  Fig.~(\ref{fig:motion_phonons})-a, the mean breathing displacement
$\langle X\rangle$ exhibits sustained oscillations
without motional damping. When phonon loss is included,
the oscillation amplitude decreases toward zero.
Meanwhile, $\langle Y\rangle$ remains zero in both
cases, consistently with the symmetry between positive
and negative transverse displacements.

Fig.~(\ref{fig:motion_phonons})-b shows the corresponding vibrational excitation.
Without motional damping, $\langle N_x\rangle$ remains
close to its initial value of unity, with small
oscillations at early times. With damping, the breathing-mode
phonon population decreases toward zero. The transverse
phonon population remains small over the displayed
interval. Thus, for these parameters, motional damping
substantially reduces the breathing displacement and
excitation even when electronic spontaneous emission
is present.

{The breathing interaction can be written as
\begin{equation}
-g_xX(S_0+S_z)
=-2g_xX|rr\rangle\langle rr|.
\end{equation}
It therefore acts only on the $|rr\rangle$ component.
Initially, the electronic state is $|+\rangle$, so
the breathing motion is governed by the harmonic
trap alone. The transverse coupling subsequently
generates a $|rr\rangle$ component, allowing the
interaction to modify the breathing dynamics.
\\
Without phonon loss, electronic spontaneous emission
does not directly remove vibrational excitation
because recoil is neglected. Moreover, the harmonic
motion remains active after population leaves the
CI subspace. These features explain why position
oscillations and a finite phonon population can
persist despite electronic relaxation. When phonon
loss is included, the reservoirs continue to remove
vibrational excitation in every electronic state,
reducing both the oscillation amplitude and the
phonon population.}

\subsection{Electronic--Vibrational Coupling and Entanglement}

The mean motion alone does not determine how the
electronic and vibrational degrees of freedom evolve
together. We therefore examine the interaction products
$\langle X S_z\rangle$ and
$\langle Y S_x\rangle$, followed by a direct
characterization of electronic--vibrational entanglement.

\begin{figure*}[!tp]
    \centering
    \includegraphics[width=\textwidth]
    {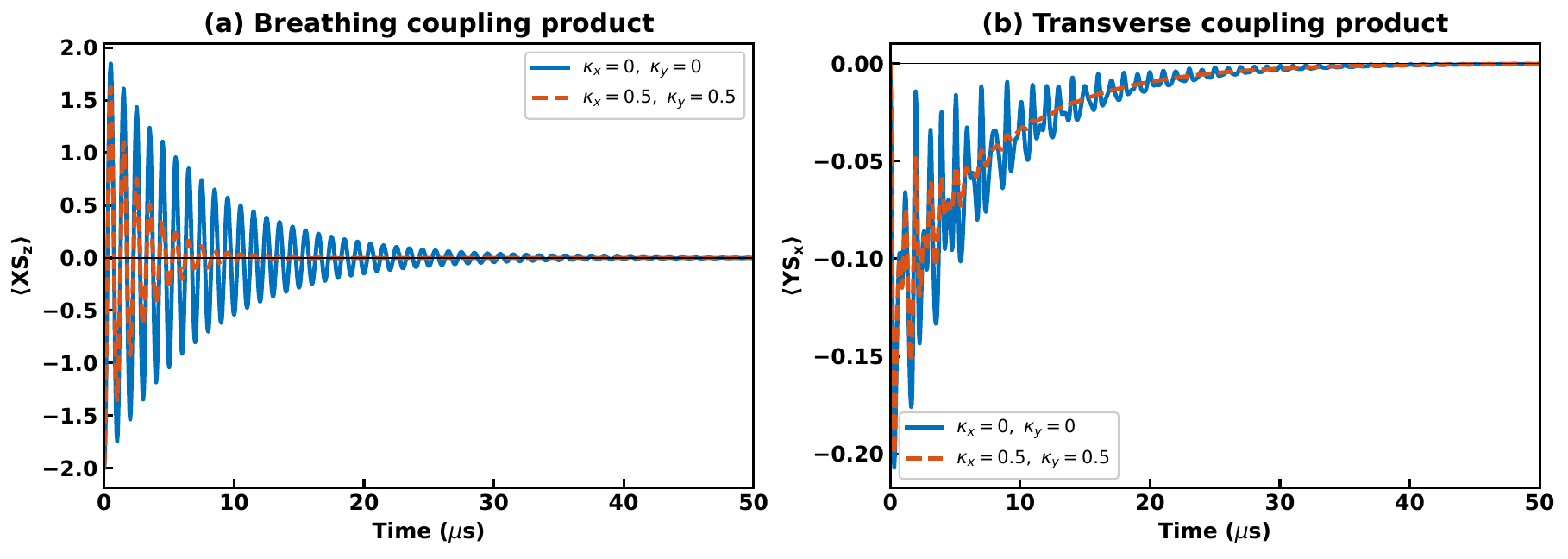}
    \caption{
    Electronic--vibrational coupling products for the
    sloped CI:
    (a) $\langle X S_z\rangle$ and
    (b) $\langle Y S_x\rangle$.
    Solid blue and dashed orange curves correspond to
    $\kappa_x=\kappa_y=0$ and
    $\kappa_x=\kappa_y=0.5\,\mu\mathrm{s}^{-1}$,
    respectively.
    Independent electronic spontaneous emission is
    included at $\gamma=0.13\,\mu\mathrm{s}^{-1}$
    per ion. The initial preparation and remaining
    parameters are the same as in
    Fig.~\ref{fig:motion_phonons}.
    }
    \label{fig:coupling_sloped}
\end{figure*}

Fig.~\ref{fig:coupling_sloped} presents the coupling
products for the sloped CI. Motional damping strongly
suppresses the oscillations of
$\langle X S_z\rangle$
[Fig.~(\ref{fig:coupling_sloped})-a].
For $\langle Y S_x\rangle$
[Fig.~(\ref{fig:coupling_sloped})-b], it reduces the
rapid oscillations, while the slower approach toward
zero remains similar in the two calculations.
The nonzero transverse expectation value indicates
a contribution from the transverse interaction during
the transient evolution. These expectation values
describe changes in the state; the Hamiltonian
coupling strengths $g_x$ and $g_y$ remain fixed.

Comparing Figs.~\ref{fig:motion_phonons}
and~\ref{fig:coupling_sloped} reveals that position
oscillations can persist after the coupling products
have substantially decayed. This behavior is consistent
with electronic relaxation transferring population
outside the CI subspace. The operators $S_z$ and $S_x$
vanish on its orthogonal complement, whereas the free
vibrational motion remains active. Persistent motion
therefore does not necessarily imply a persistent
mean contribution from the electronic--vibrational
interaction.

The coupling products alone do not establish whether
the electronic and vibrational subsystems are entangled.
To address this question, we calculate their negativity,
\begin{equation}
\label{negativity}
\mathcal N_{\mathrm{el:ph}}(t)
=
\frac{\left\|\rho^{T_{\mathrm{el}}}(t)\right\|_1-1}{2},
\end{equation}
where $T_{\mathrm{el}}$ denotes the partial transpose
over the complete four-dimensional electronic space
of the two ions, and
$\|B\|_1=\operatorname{Tr}\sqrt{B^\dagger B}$
is the trace norm \cite{VidalWerner2002}. Equivalently, the negativity is the sum
of the absolute values of the negative eigenvalues
of $\rho^{T_{\mathrm{el}}}$. A positive value certifies
entanglement between the electronic subsystem and
the two vibrational modes considered jointly.
A zero value does not generally establish separability
for this bipartition.

\begin{figure}[t]
    \centering
    \includegraphics[width=\columnwidth]
    {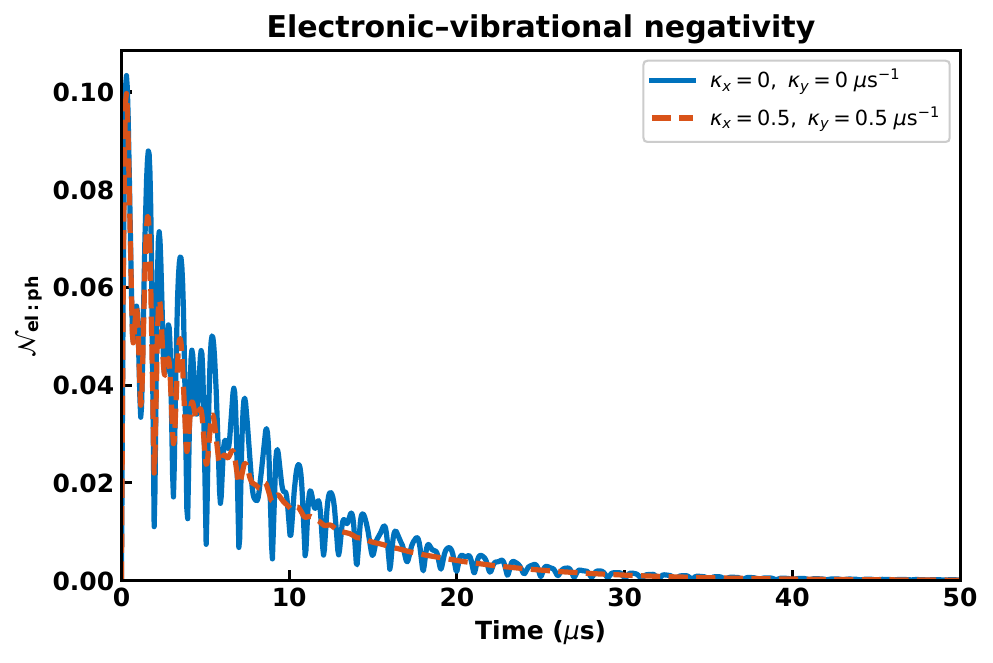}
    \caption{
    Electronic--vibrational negativity for the sloped CI,
    evaluated between the complete two-ion electronic
    subsystem and both vibrational modes jointly.
    Solid blue and dashed orange curves correspond to
    $\kappa_x=\kappa_y=0$ and
    $\kappa_x=\kappa_y=0.5\,\mu\mathrm{s}^{-1}$,
    respectively.
    The electronic decay rate is
    $\gamma=0.13\,\mu\mathrm{s}^{-1}$ per ion.
    The initial preparation and remaining parameters
    are the same as in Fig.~\ref{fig:motion_phonons}.
    The initial negativity is zero; the rapid initial
    rise is compressed on the displayed timescale.
    }
    \label{fig:negativity_sloped}
\end{figure}

The initial preparation is a product between electronics
and motion, giving
$\mathcal N_{\mathrm{el:ph}}(0)=0$.
As shown in Fig.~\ref{fig:negativity_sloped},
the negativity subsequently becomes positive,
demonstrating that the vibronic interaction generates
electronic--vibrational entanglement. The subsequent oscillations show that the
electronic--vibrational entanglement varies
nonmonotonically during the coupled evolution.

Adding phonon loss reduces many of the entanglement
peaks and suppresses the pronounced oscillatory structure.
However, the curves cross, so the damped negativity
is not smaller at every instant. Both curves approach zero on a similar overall
timescale. For the parameters examined, phonon
loss modifies the transient oscillations more
visibly than the overall decay timescale.

Together, the coupling products and negativity
distinguish the decay of mean interaction contributions
from changes in quantum correlations. The results
support suppression of transient entanglement
oscillations by motional damping; they do not imply
that the fixed Hamiltonian couplings or the conical
intersection itself disappear.

\subsection{Influence of Electronic Emission on the
Damped Breathing Dynamics}
\begin{figure*}[!tp]
    \centering
    \includegraphics[width=\textwidth]
    {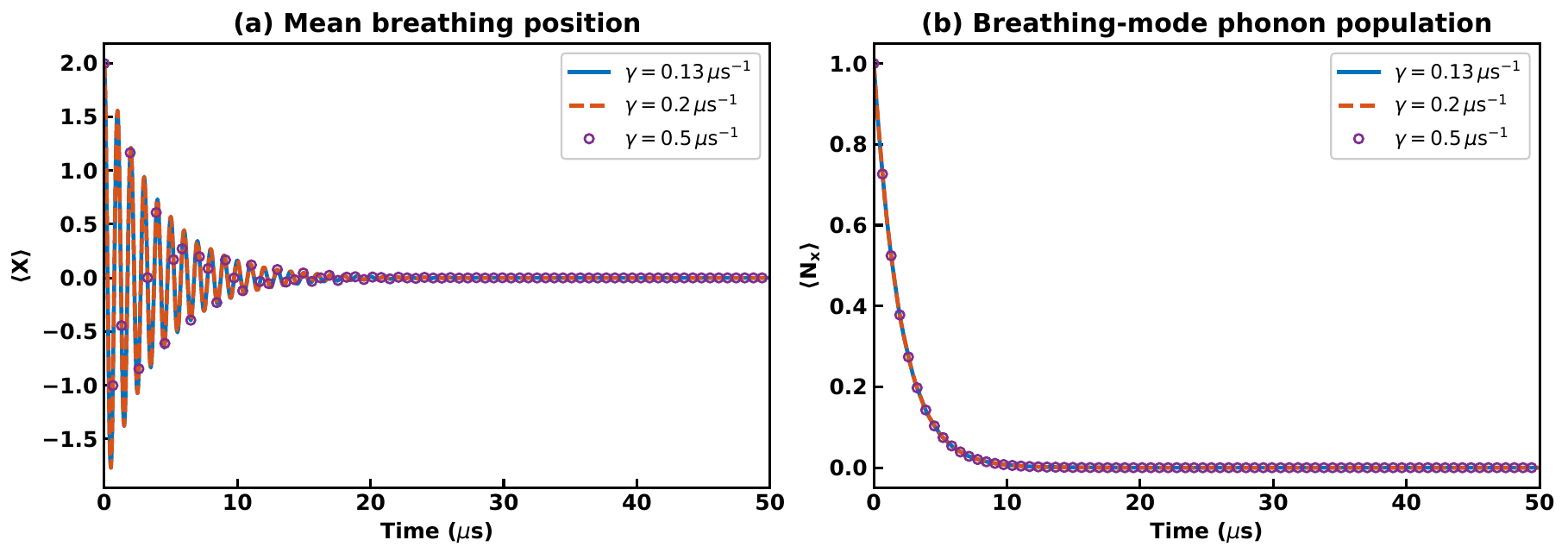}
    \caption{
    Influence of electronic spontaneous emission on
    vibrational dynamics near the sloped CI at fixed
    motional damping.
    (a) Mean dimensionless breathing position
    $\langle q_x/q_0\rangle$.
    (b) Mean breathing-mode phonon population
    $\langle N_x\rangle$.
    Solid blue and dashed orange curves, and open
    purple circles, correspond to
    $\gamma=0.13$, $0.2$, and
    $0.5\,\mu\mathrm{s}^{-1}$, respectively.
    Both motional damping rates are fixed at
    $\kappa_x=\kappa_y=0.5\,\mu\mathrm{s}^{-1}$.
    The initial state is
    $|\alpha_x=1\rangle\otimes|0_y\rangle\otimes|+\rangle$.
    All remaining parameters are unchanged across
    the three calculations.
    }
   \label{fig:gamma_sloped}
\end{figure*}

We next test the sensitivity of breathing-mode
relaxation to the electronic decay rate.
Fig.~\ref{fig:gamma_sloped} presents the mean position
and phonon population for three values of $\gamma$
at fixed $\kappa$.

In Fig.~(\ref{fig:gamma_sloped})-a, the mean breathing position undergoes
oscillations with a decreasing amplitude and approaches
zero over the displayed interval. The three trajectories
remain close, indicating that changing the electronic
decay rate has only a modest influence on this mean
motional observable under the chosen conditions.
The dominant visible behavior is the attenuation
associated with motional damping.

Fig.~(\ref{fig:gamma_sloped})-b shows a corresponding decrease in the
breathing-mode phonon population from its initial
value close to unity toward zero. Small oscillations
are superimposed on the initial relaxation, reflecting
the coupled evolution rather than a strictly
exponential decay. Nevertheless, the curves for
the three electronic decay rates nearly overlap
on the scale shown. Thus, at the fixed motional damping rate considered,
both mean breathing observables depend only weakly
on $\gamma$ over the parameter range examined.

\subsection{Motional Damping near the Peaked Conical Intersection}
\begin{figure*}[!tp]
    \centering
    \includegraphics[width=\textwidth]
    {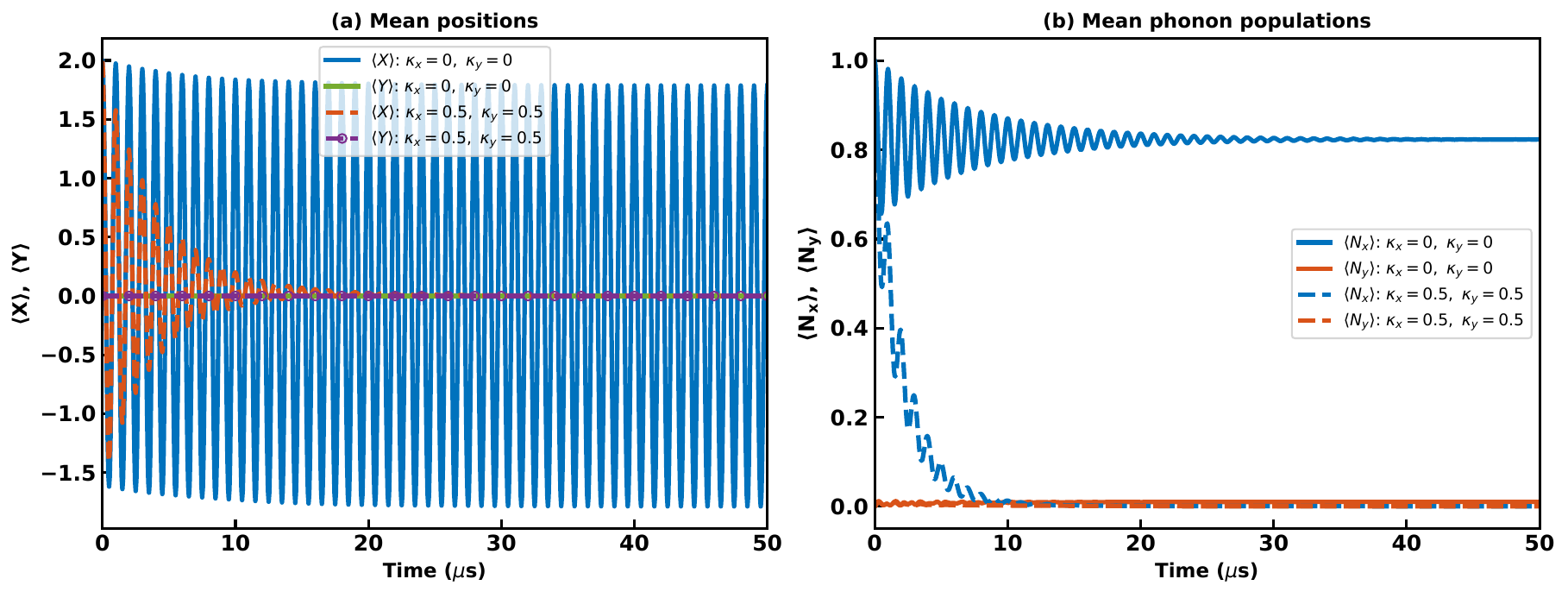}
    \caption{
    Effect of motional damping on vibrational dynamics
    near the peaked CI in the presence of electronic
    spontaneous emission.
    (a) Mean dimensionless positions
    $\langle X\rangle=\langle q_x/q_0\rangle$
    and $\langle Y\rangle=\langle Q_y/Q_0\rangle$.
    (b) Mean phonon populations
    $\langle N_x\rangle$ and $\langle N_y\rangle$.
    Solid and dashed curves correspond to
    $\kappa_x=\kappa_y=0$ and
    $\kappa_x=\kappa_y=0.5\,\mu\mathrm{s}^{-1}$,
    respectively.
    The electronic decay rate is fixed at
    $\gamma=0.13\,\mu\mathrm{s}^{-1}$ in both cases.
    The initial state is
    $|\alpha_x=1\rangle\otimes|0_y\rangle\otimes|+\rangle$.
    Mode frequencies are
    $\omega_x/(2\pi)=1\,\mathrm{MHz}$ and
    $\omega_y/(2\pi)=1.6\,\mathrm{MHz}$.
    In the Hamiltonian convention defined above,
    $g_x/(2\pi\hbar)=-0.1\,\mathrm{MHz}$ and
    $g_y/(2\pi\hbar)=0.1\,\mathrm{MHz}$.
    The transverse mean-position curves overlap at zero.
    }
    \label{fig:motion_peaked}
\end{figure*}
Removing the scalar term $-g_xX\otimes S_0$ from
the sloped-CI Hamiltonian provides a reference for
examining how the common tilt of the potential-energy
surfaces influences vibrational relaxation.
Fig.~\ref{fig:motion_peaked} presents the peaked-CI
results for the same initial preparation and parameters
as the sloped case in Fig.~\ref{fig:motion_phonons}.

The mean positions exhibit similar qualitative behavior
in both geometries. As in
Fig.~(\ref{fig:motion_phonons})-a, the breathing
displacement in Fig.~(\ref{fig:motion_peaked})-a
continues to oscillate without phonon loss, whereas
motional damping progressively suppresses its amplitude.
The transverse mean position remains zero in both
geometries because of the reflection symmetry of the
transverse distribution.

A clearer difference appears in the breathing-mode
phonon population. In the sloped case
[Fig.~(\ref{fig:motion_phonons})-b],
$\langle N_x\rangle$ remains close to unity without
motional damping and decreases almost smoothly when
phonon loss is introduced. In the peaked reference
[Fig.~(\ref{fig:motion_peaked})-b], the initial
evolution instead exhibits pronounced oscillations.
Without phonon loss, these oscillations diminish
and the population approaches approximately $0.82$;
with damping, the excitation decreases toward zero.

This contrast follows from the different breathing
forces. In the sloped geometry, the interaction
$-g_x X(S_0+S_z)$ vanishes for the initially
occupied $|+\rangle$ state. Removing the scalar tilt
leaves $-g_x X S_z$, which contributes
$g_xX$ to its diabatic potential,
\begin{equation}
V_+^{\mathrm p}(X)
=\frac{\hbar\omega_x}{4}X^2+g_xX.
\end{equation}
Its minimum is at
$X_+^{\mathrm{min}}=-2g_x/(\hbar\omega_x)=0.2$,
rather than zero in the sloped $|+\rangle$ potential.
Although the initial wavepacket is centered at $\langle X(0)\rangle=2$
in both calculations, it therefore experiences
different initial forces. The displaced potential
also permits an exchange between interaction energy
and bare-mode excitation, accounting for the more
pronounced phonon-population oscillations in the
peaked reference.

Despite this difference in the transient excitation,
both geometries retain motional energy after electronic
relaxation when phonon loss is absent. The free
vibrational motion remains active outside the CI
subspace, while the recoil-free electronic decay
does not directly remove phonons. Motional damping
removes this residual excitation in both cases.

\begin{figure*}[!tp]
    \centering
    \includegraphics[width=\textwidth]
    {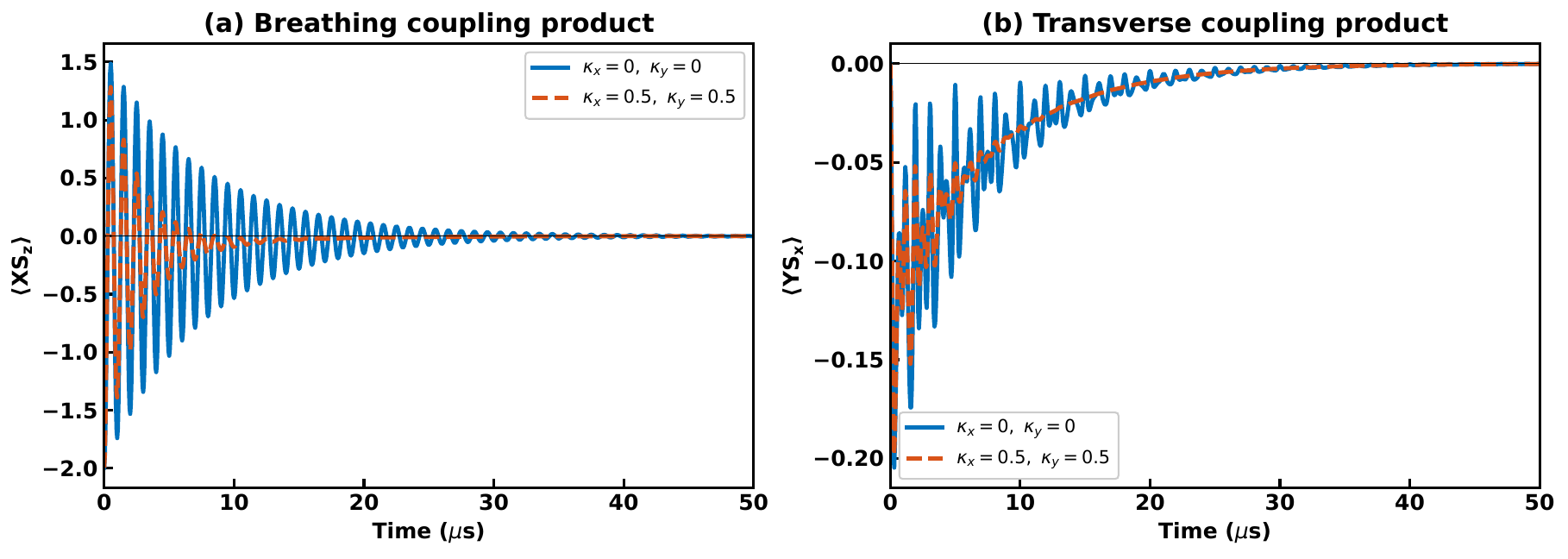}
    \caption{
    Electronic--vibrational coupling products for the
    peaked CI:
    (a) $\langle {X}S_z\rangle$ and
    (b) $\langle {Y}S_x\rangle$.
    Solid blue and dashed orange curves correspond to
    $\kappa_x=\kappa_y=0$ and
    $\kappa_x=\kappa_y=0.5\,\mu\mathrm{s}^{-1}$,
    respectively. Electronic spontaneous emission is
    included in both cases at
    $\gamma=0.13\,\mu\mathrm{s}^{-1}$ per ion.
    The initial preparation and remaining parameters
    are the same as in Fig.~\ref{fig:motion_peaked}.
    }
    \label{fig:coupling_peaked}
\end{figure*}

In contrast to the marked difference in phonon
populations, the coupling products in
Fig.~\ref{fig:coupling_peaked} respond qualitatively
similarly to those of the sloped geometry in
Fig.~\ref{fig:coupling_sloped}. In both cases,
phonon loss suppresses the breathing-product
oscillations and reduces the rapid transverse
oscillations.

\begin{figure}[t]
    \centering
    \includegraphics[width=\columnwidth]
    {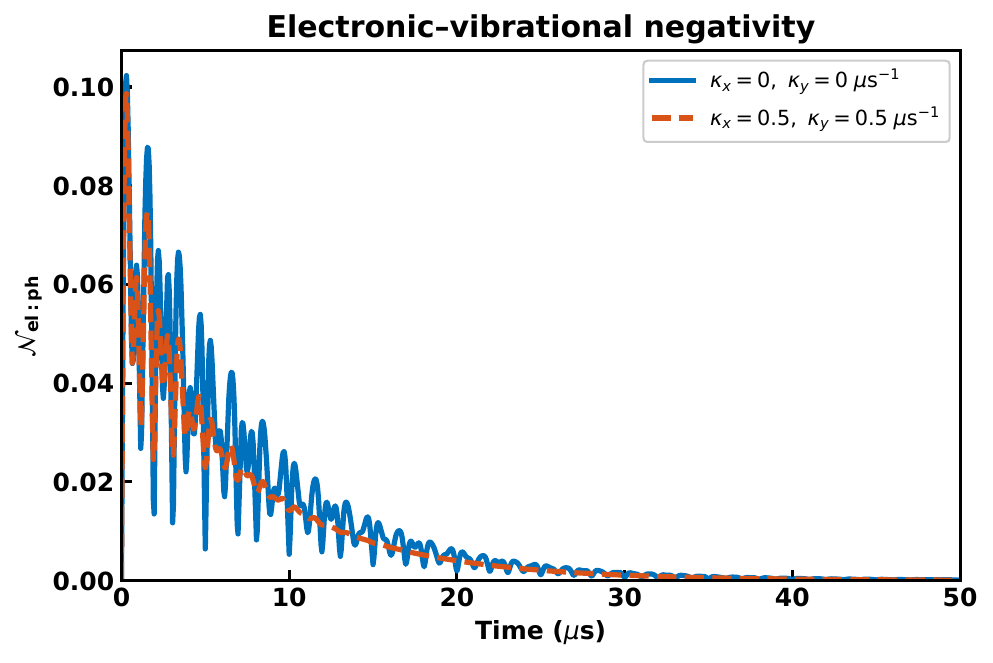}
    \caption{
    Electronic--vibrational negativity for the peaked CI.
    Solid blue and dashed orange curves correspond to
    $\kappa_x=\kappa_y=0$ and
    $\kappa_x=\kappa_y=0.5\,\mu\mathrm{s}^{-1}$,
    respectively.
    Electronic spontaneous emission is included at
    $\gamma=0.13\,\mu\mathrm{s}^{-1}$ per ion.
    The initial preparation and remaining parameters
    are the same as in Fig.~\ref{fig:motion_peaked}.
    }
    \label{fig:negativity_peaked}
\end{figure}

The negativity defined in Eq. (\ref{negativity}) provides complementary
information about the peaked-CI dynamics
[Fig.~\ref{fig:negativity_peaked}].
It initially rises from zero, demonstrating the
generation of electronic--vibrational entanglement,
and subsequently exhibits oscillations with a
decreasing envelope. Motional damping suppresses
many of the peaks and smooths the oscillatory
structure, although it does not lower the negativity
at every instant. The broadly similar negativity dynamics in the two
geometries contrasts with their different
phonon-population responses. Thus, the geometric
dependence of the mean vibrational excitation is
more pronounced than that of the negativity for
the parameters examined.

\subsection{Dependence on the Motional Damping Rate}
\begin{figure*}[!tp]
    \centering
    \includegraphics[width=\textwidth]
    {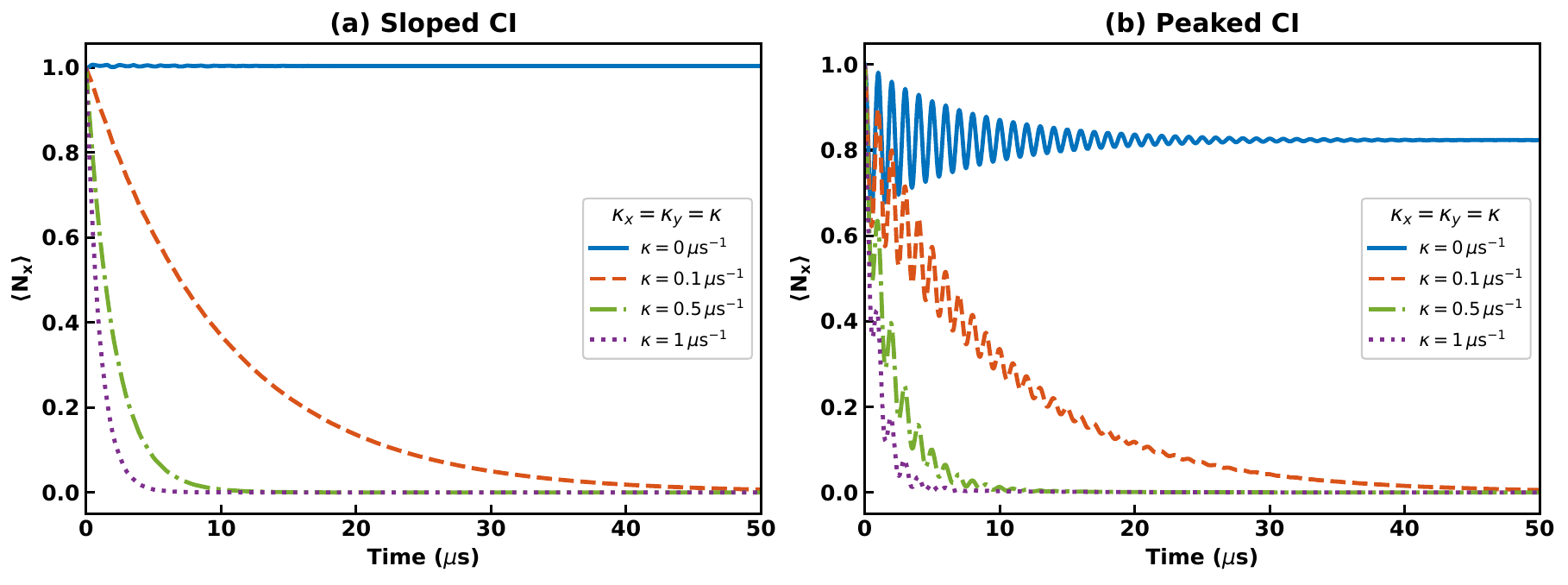}
    \caption{
    Dependence of the mean breathing-mode phonon
    population $\langle N_x\rangle$ on the motional
    damping rate for (a) the sloped CI and
    (b) the peaked CI.
    Both modes have equal damping rates,
    $\kappa_x=\kappa_y=\kappa$, with
    $\kappa=0$, $0.1$, $0.5$, and
    $1\,\mu\mathrm{s}^{-1}$.
    Independent electronic spontaneous emission
    is included at a fixed rate
    $\gamma=0.13\,\mu\mathrm{s}^{-1}$ per ion.
    The initial state is
    $|\alpha_x=1\rangle\otimes|0_y\rangle
    \otimes|+\rangle$.
    The mode frequencies are
    $\omega_x/(2\pi)=1\,\mathrm{MHz}$ and
    $\omega_y/(2\pi)=1.6\,\mathrm{MHz}$. The coupling parameters are
    $g_x/(2\pi\hbar)=-0.1\,\mathrm{MHz}$ and
    $g_y/(2\pi\hbar)=0.1\,\mathrm{MHz}$.
    }
    \label{fig:motional_damping_rates}
\end{figure*}

We finally examine whether the contrasting relaxation
patterns persist as the phonon-loss rate changes.
Fig.~\ref{fig:motional_damping_rates} compares
the breathing-mode phonon populations for four
values of $\kappa$ in both geometries.

For the sloped CI [Fig.~(\ref{fig:motional_damping_rates})-a], the phonon population
remains close to its initial value of unity when
motional damping is absent. Introducing phonon loss
produces a smooth decrease, with larger $\kappa$
leading to faster depletion. 

The peaked CI [Fig.~(\ref{fig:motional_damping_rates})-b] exhibits a more pronounced
oscillatory response. Without motional damping,
$\langle N_x\rangle$ undergoes transient oscillations
before approaching approximately $0.82$ over the
displayed interval. With phonon loss, oscillations
remain visible during the initial relaxation,
but their duration decreases as $\kappa$ increases.
For every nonzero damping rate shown, the phonon
population approaches zero on a timescale that
becomes shorter with increasing $\kappa$.

\section{Conclusions}\label{Conclusions}

We have investigated motional damping of vibronic
dynamics near sloped and peaked conical intersections
in two trapped Rydberg ions. Using a local Lindblad
master equation, we included independent electronic
spontaneous emission together with zero-temperature
phonon loss from both vibrational modes. We evaluated mean positions, phonon populations,
electronic--vibrational coupling products, and
negativity to characterize relaxation and
quantum correlations.

For the parameters and initial preparation considered,
the two geometries exhibit distinct transient responses.
The sloped CI produces nearly smooth relaxation
of the breathing-mode phonon population, whereas
the peaked CI exhibits pronounced oscillations.
This difference reflects the electronic-state-dependent
forces and the position of the initial wavepacket
relative to the diabatic potential minima.
Increasing the motional damping rate accelerates
the depletion of breathing-mode excitation in both
geometries, while reducing the duration of the
oscillatory transient in the peaked case.

The calculations also distinguish electronic relaxation
from direct vibrational cooling. In the adopted
recoil-free model, electronic emission does not
directly remove phonons, and residual motional
excitation can remain in the absence of phonon loss.
Motional damping continues to act after electronic
relaxation and removes this residual excitation.
For the sloped geometry, the mean breathing position
and phonon population remain only weakly sensitive
to the electronic decay rate over the range examined
at fixed motional damping. The coupling products decay even when residual position
oscillations persist, consistent with electronic
relaxation reducing the interaction contribution
while leaving free vibrational motion active. The negativity exhibits broadly similar dynamics
in both geometries, despite their different
phonon-population responses. Motional damping
suppresses many entanglement peaks and reduces
the oscillatory structure, although its effect
is not a uniform reduction at every instant.
These findings show how the common surface tilt
modifies transient vibrational relaxation in the
presence of both dissipative channels.

These results motivate future studies of controlled
vibronic dynamics, in which tailored driving and
engineered motional dissipation could be combined
to steer vibrational motion and electronic--vibrational
entanglement near conical intersections.
\bibliography{references}
\end{document}